\documentclass[prl,amsmath,amssymb,preprintnumbers,nofootinbib, reprint,notitlepage,longbibliography]{revtex4-2}
\usepackage{amsmath,amssymb,slashed}
\usepackage{pgfplots,graphicx,booktabs}
\pgfplotsset{compat=1.17}
\usepackage[colorlinks=true,linkcolor=blue,urlcolor=blue,citecolor=blue]{hyperref}
\newcommand{\arcosh}{\operatorname{arcosh}}

\newcommand{\sech}{\operatorname{sech}}
\newcommand{\Go}{\Gamma_{\rm oct}}
\newcommand{\Gc}{\Gamma_{\rm cusp}}
\newcommand{\cA}{\mathcal{A}}
\newcommand{\cF}{\mathcal{F}}
\newcommand{\cM}{\mathcal{M}}

\begin{document}

\title{Coulomb branch at strong coupling}

\author{A.V.~Belitsky}
\affiliation{Department of Physics, Arizona State University, Tempe, AZ 85287-1504, USA}

\begin{abstract}
We construct the string worldsheets dual to the off-shell Sudakov form factor and the four-leg amplitude in planar 
$\mathcal N=4$ super Yang-Mills theory by moving to its Coulomb branch at strong coupling, and find their areas 
in closed form. The inverse power of $\pi$ in the octagon anomalous dimension receives a clear geometric origin, 
and the one-loop worldsheet correction reproduces its subleading term. The off-shell worldsheet is a flux tube carrying 
a varying density of scalar holes.
\end{abstract}

\maketitle

\section*{Introduction}

A charged particle never travels alone: it is dressed by a cloud of soft and collinear
virtual quanta. As a result, the amplitude for it to scatter elastically, without emitting real
radiation, is suppressed by the exponential of a double logarithm of the infrared cutoff. The
coefficient of this double logarithm is the Sudakov exponent, and
already in QED the off-shell exponent is twice the on-shell
one~\cite{Sudakov:1954sw,Jackiw:1968zz}.

In planar $\mathcal{N}=4$ super Yang-Mills (sYM) theory the relation is richer. On its Coulomb branch, 
where scalar vacuum expectation values (vevs) give masses to external W-bosons while internal lines 
remain massless, the four-leg amplitude is governed not by the cusp anomalous dimension $\Gc$ but 
by the octagon anomalous dimension $\Go$~\cite{Caron-Huot:2021usw}, known exactly from integrability~\cite{Coronado:2018ypq,Coronado:2018cxj,Belitsky:2019fan,Belitsky:2020qrm,Belitsky:2020tzc,Belitsky:2020qir},
\begin{equation}
\Go(g)=\frac{2}{\pi^2}\log\cosh(2\pi g)\,,\qquad g=\frac{\sqrt\lambda}{4\pi}\,.
\label{eq:Goct}
\end{equation}
The off-shell Sudakov form factor of two W-bosons with virtuality $M^2$, produced by a local half-BPS
operator with Euclidean momentum $q^2=-Q^2$, obeys~\cite{Belitsky:2022itf,Belitsky:2023ssv}
\begin{equation}
\log\cF^{\rm off}_2=-\frac{\Go(g)}{2}L^2-D(g)+O(M^2)\,,
\label{eq:BBPS}
\end{equation}
with $L=\log(Q^2/M^2)$ and $D(g)=\frac14\log[\sinh(4\pi g)/(4\pi g)]$. It equals twice the logarithm of the null 
octagon, i.e., the square root of a polarized four-point correlator with infinitely large R-charges with 
nearest-neighbor distances approaching the light cone~\cite{Coronado:2018ypq,Coronado:2018cxj}. The 
interpolation of $\Go$ to the cusp-regime as the internal mass is turned off was studied in 
Refs.~\cite{Walking,Calisto:2026xfb} and generalized to non-supersymmetric theories in Ref.\ \cite{BelBorkZhuk}. 
From the operator product expansion viewpoint, null limits are dominated by large-spin exchanges, i.e., by the 
Gubser--Klebanov--Polyakov (GKP) flux tube~\cite{Gubser:2002tv}, with higher twist carried by scalar holes. 
The double logarithm then starts with $\Gc$ and is corrected by cumulants of hole energies~\cite{Belitsky:FluxTube}, 
and the octagon emerges when both channels carry macroscopic hole gases whose Gaussian fluctuations
convert $\Gc$ into $\Go$~\cite{Belitsky:HoleGas}.

At weak coupling, $\Go=\Gc=4g^2+\dots$, and Sudakov's factor of two is recovered. At strong
coupling, $\Gc=2g+\dots$ but $\Go=4g/\pi+\dots$. An inverse power of the transcendent is unusual for a
semiclassical string, whose areas are built from logarithms. Where does $1/\pi$ come from? We
answer this question by solving the string problem. We construct the minimal surfaces dual to
the off-shell form factor and four-leg amplitude, find their areas exactly, compute the leading
one-loop correction, and identify the strong-coupling counterpart of the hole gas. At each step
we contrast with the familiar on-shell case of Alday and Maldacena (AM)~\cite{Alday:2007hr}.

\section*{Off-shell kinematics in AdS}

In T-dual coordinates~\cite{Alday:2007hr}, momenta become segments of a boundary contour. On the
Coulomb branch, each segment also carries a jump of the six-vector of 
vevs~\cite{Alday:2009zm,Caron-Huot:2021usw,Walking}. We take two complex vevs in a two-plane of 
$\mathbb R^6$,
\begin{equation}
\mathbf{v}_\pm=m(\cosh a,\pm i\sinh a,0,0,0,0)\,,\qquad M=2m\sinh a\,.
\label{eq:vevs}
\end{equation}
The internal mass is $|\mathbf v_\pm|=m$. The off-shell regime is $m\to0$ at fixed $M$, where
$\mathbf v_\pm\to\frac{M}{2}(1,\pm i,0,0,0,0)$ become null. With the mostly-minus metric for
boundary vectors, the ten-dimensional null condition $x_{i,i+1}^2-(\mathbf v_+-\mathbf v_-)^2=0$
makes each dual chord spacelike, $p_i^2=x_{i,i+1}^2=-M^2$. All external data lie in the Euclidean 
region~\cite{Walking}.

We use the AdS$_5\times$S$^5$ metric with unit radius,
\begin{equation}
ds^2=ds^2_{\rm AdS}+d\psi^2+\dots\,,
\label{eq:metric}
\end{equation}
where $ds^2_{\rm AdS} = [dr^2-\eta_{\mu\nu}dy^\mu dy^\nu]/r^2$ with the boundary at $r=0$ and $\psi$ being the angle 
on the great circle of S$^5$ selected by the vevs. Each W-boson is a BPS geodesic over its chord $p_i=x_{i+1}-x_i$, 
fixed by two conditions. It is the AdS semicircle $r^2-(y-y_c)^2=M^2/4$, with $(y-y_c)\parallel v$, centered at the chord midpoint
$y_c=\frac12(x_i+x_{i+1})$ where $v=p_i/M$. Its ten-dimensional line element vanishes, $ds^2_{\rm AdS}+d\psi^2=0$. The 
solution,
\begin{equation}
y=y_c+\frac{M}{2}\,v\tanh u\,,\qquad r=\frac{M}{2}\sech u\,,\qquad \psi=iu\,,
\label{eq:BPS}
\end{equation}
is a {\sl BPS arc}, where $u$ is the AdS proper length. On the worldsheet it is reached on a
{\sl BPS strip}, a region where the embedding depends on $u$ alone. The strip carries zero area
and is the zero-energy reference for external states. At finite $m$ the arc ends on the probe
brane $r=m$ at $u=\pm a$, where $(\cos\psi,\sin\psi)=(\cosh a,\pm i\sinh a)$ reproduces the vevs.

This is the first contrast with the on-shell case. There, the regulator is the D3-brane itself: the string ends on it, and 
far from it the surface is the homogeneous null cusp~\cite{Alday:2007hr,Alday:2009zm}. Off shell, there is no brane. 
The imaginary sphere angle survives $m\to0$ and replaces the cutoff by zero-area legs; dropping it would return the
on-shell cusp.

\section*{Reduction to sinh-Gordon}

\begin{figure*}[t]
\centering
\includegraphics[width=0.92\textwidth]{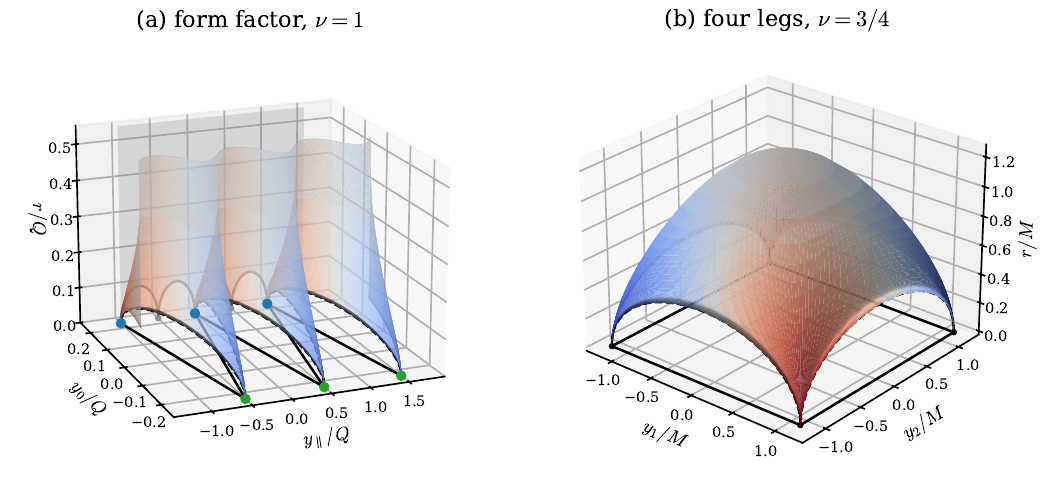}
\caption{Classical worldsheets in the coordinates $(y,r)$ of Eq.~\eqref{eq:metric}, colored by the
boundary time $y_0$. (a) Form factor at $\nu=1$, $Q/M=2\cosh(\pi/2)\approx5.0$: three periods of the
zigzag contour (black, $r=0$), whose vertices alternate in time (blue, green). The surface hangs
from the BPS arcs (dashed) and rises into a tube towards the operator at $r\to\infty$ (truncated
at $r=0.55\,Q$); the back wall shows its projection along $y_0$. (b) Four legs at $\nu=3/4$,
$S/M^2=2\cosh(3\pi/4)\approx10.6$: a smooth dome whose rim is formed by the BPS arcs.}
\label{fig:worldsheets}
\end{figure*}

Let $Y$ be the AdS embedding coordinate, $Y^+=1/r$, $Y^-=(r^2+\eta_{\mu\nu}y^\mu y^\nu)/r$,
$Y^\mu=y^\mu/r$, with $Y^+Y^--\eta_{\mu\nu}Y^\mu Y^\nu=1$. All surfaces below lie in an AdS$_3$
subspace and on the great circle $\psi$. In the conformal coordinate $w=\tau+iu$ we keep $\psi=iu$, so
that $u$ continues the arc parameter and $\tau$ runs along the legs. Conformal gauge then
requires $|\partial_uY|^2=|\partial_\tau Y|^2+1$, which we solve by $|\partial_\tau Y|=\sinh\alpha$,
$|\partial_uY|=\cosh\alpha$. The induced metric is $\sinh^2\alpha\,|dw|^2$, the area is
$\cA=\int d\tau\,du\,\sinh^2\alpha$, and $\alpha$ measures how much the motion in AdS exceeds
that on the sphere, with $\alpha\to0$ landing on the BPS strips. Writing the traceless second fundamental
form along the AdS normal as $K_{\tau\tau}=-K_{uu}=\tanh\alpha\,\partial_\tau\theta$,
$K_{\tau u}=\tanh\alpha\,\partial_u\theta$, the Gauss and Codazzi equations become
\begin{equation}
\Delta\alpha=\sinh\alpha\cosh\alpha-\frac{\sinh\alpha}{\cosh^3\alpha}|\nabla\theta|^2,
\ \ \nabla\!\cdot\!(\tanh^2\!\alpha\,\nabla\theta)=0.
\label{eq:SG}
\end{equation}
Here $\nabla=(\partial_\tau,\partial_u)$ and $\Delta=\nabla^2$. Only $\nabla\theta$ is physical,
so $\theta$ can wind. With $w=\rho\,e^{i\phi}$, the solutions of interest have $\theta=-\nu\phi$;
the {\sl vortex charge} $\nu$ labels the family and is fixed by the kinematics below. For the form
factor, the operator sits at $\rho=0$, where its periodic Wilson-loop
image~\cite{Alday:2007hr,Maldacena:2010kp} forces the critical source
$\alpha\simeq-\log\rho-\log(-\log\rho)$. As $\rho\to\infty$, $\alpha\to0$, and the far region of
the $w$-plane becomes the BPS strips, mapped onto the arcs~\eqref{eq:BPS}; see the left panel 
in Fig.~\ref{fig:worldsheets}.

Here the two regimes, i.e., the on- and off-shell, part ways in solvability. In the Pohlmeyer
reduction~\cite{Pohlmeyer:1975nb,Alday:2009yn,Grigoriev:2007bu} a surface is encoded in the
holomorphic AdS stress tensor and a reduced scalar. On-shell four legs have no cross ratio: the
stress tensor is constant, the reduced field vanishes, and the surface is the explicit AM
solution~\cite{Alday:2007hr}. For the on-shell form factor, the operator and the periodicity break
the conformal group; the reduced problem remains a genuine two-dimensional equation, and the area
requires a Y-system~\cite{Alday:2007he,Maldacena:2010kp}. Off shell, $\psi=iu$ fixes the stress
tensor to a constant, the legs recede to infinity, the insertion is a single point, and the
kinematics enters only through $\nu$. The problem becomes rotationally symmetric and reduces to a
radial ODE, a deformed Painlev\'e III equation~\cite{McCoy:1976cd}. The surfaces are transcendental, 
but their areas and momentum maps follow from two identities discussed in the next paragraph. For four 
legs, the off-shell problem is thus the harder one; for the form factor it is the easier one.

\section*{Exact area and the momentum map}

With $\alpha=\alpha(\rho)$, the combination $P=\rho^2\alpha'^2-\rho^2\sinh^2\alpha-\nu^2\sech^2\alpha$
obeys the Pohozaev identity~\cite{Pohozaev:1965} $P'=-2\rho\sinh^2\alpha$. The critical source
gives $P(0)=1$ and the BPS tail $P(\infty)=-\nu^2$, whence
\begin{equation}
\cA_{\rm FF}=\pi\left(1+\nu^2\right)\,.
\label{eq:AreaNu}
\end{equation}
The momenta follow from the frame. Along the leg rays $\phi=0,\pi$, the normal $N$ and the tangent
$e_2$ rotate into each other by a Lorentz boost; $e_2$ starts along the translation by $q$ at the
operator and ends along the chord of the leg. The accumulated rapidity is
\begin{equation}
b=\nu\int_0^\infty\frac{d\rho}{\rho}\,\frac{\sinh\alpha}{\cosh^2\alpha}\,,\qquad Q=2M\cosh b\,,
\end{equation}
since the two legs of a period are boosted by $\pm b$: $p_{1,2}=M(\pm\sinh b,\cosh b)$ in
components (time, along $q$). Below we show that $b=\pi\nu/2$, which gives
\begin{equation}
\log\cF^{\rm off}_2=-2g\left[\pi+\frac4\pi\arcosh^2\frac{Q}{2M}\right]+O(g^0)\,.
\label{eq:FFexact}
\end{equation}
At large $Q$ this yields $\Go=4g/\pi$, and no single logarithm of $Q^2/M^2$ appears in the result. On shell, the
edges of the cusps produce single logarithms, the collinear anomalous dimension~\cite{Alday:2007hr}. Off shell, 
it is absent at strong coupling, as at weak coupling~\cite{Belitsky:2022itf,Belitsky:2023ssv}.

The origin of $1/\pi$ is now transparent. At large $\nu$, Eq.~\eqref{eq:SG} becomes algebraic, $\cosh^2\alpha=\nu/\rho$ 
for $\rho<\nu$ and $\alpha=0$ outside: the worldsheet is a fat disk of radius $\nu$ glued to the BPS strips. Its area,
$2\pi\nu^2\int_0^1(1-x)\,dx$ with $x=\rho/\nu$, grows as $\pi\nu^2$. The boost, in contrast, accumulates only along a 
radius, $b\simeq\nu\int_0^1\!\sqrt{(1-x)/x}\,dx=\pi\nu/2$, so $L\simeq2b$ grows as $\pi\nu$. The area scales with the disk's 
area and the logarithm with its radius, which leaves $1/\pi$: pure geometry. On shell, by contrast, the double logarithm is a 
local cusp effect: each cusp contributes a triangle of area $L^2/8$ in logarithmic coordinates, uniformly covered by the 
homogeneous solution. Off shell, there are no cusps, and the double logarithm accumulates over a disk whose geometry 
changes from cusp-like at the center to BPS-like at its rim.

The relation $b=\pi\nu/2$ is the most delicate classical statement, because the parabolic source
degenerates the frame at $\rho=0$. To resolve it, we embed the form factor in the family of surfaces with a
smooth conical center, $\alpha\simeq-p\log\rho$ with $0<p<1$, for which frame transport and closure
of adjacent legs give
\begin{equation}
\sinh b_p=\frac{\sinh(\pi\nu/2)}{\sin(\pi p/2)}\,.
\label{eq:pfamily}
\end{equation}
A comparison principle shows that the family and its boost converge to the critical solution as
$p\to1$, which yields $b=\pi\nu/2$. The reconstructed surface independently reproduces
$Q/M=2\cosh(\pi\nu/2)$.

\section*{Four legs and the octagon}

For the four-leg amplitude, its matrix element of the identity operator, so there is no insertion and the center is 
regular. Alternating vevs make the sphere angle take values $\pm ia$ on alternating boundary segments, and four 
legs require two turns around the center: $w\simeq z^2$ in a smooth coordinate $z$, the $p=1/2$ member of the
family above. The Pohozaev identity gives $P(0)=1/4$ per sheet, and Eq.~\eqref{eq:pfamily} with closure of the 
four legs gives $\sqrt{ST}=2M^2\cosh(\pi\nu)$, for Euclidean values of Mandelstam invariants $S=-s$, $T=-t$. Hence
\begin{equation}
\cA_4=\frac{\pi}{2}+\frac{2}{\pi}\arcosh^2\frac{\sqrt{ST}}{2M^2}\,.
\label{eq:A4}
\end{equation}
Dependence on $S/T$ drops out because the only cross ratios are $U=V=M^4/(ST)$; in the bulk it is
an SO(2,4) boost.

In Ref.\ \cite{Caron-Huot:2021usw}, the authors demonstrated that the four-leg amplitude is the octagon. 
The strong-coupling form of the latter was found in \cite{Bargheer:2019exp} by resumming the
integrable dynamics of magnon excitations on top of the BMN vacuum. Our
kinematics sits on their diagonal $z\bar z=1$, with $z=-e^{-\sigma}$ and
$\sigma=2\arcosh(\sqrt{ST}/2M^2)$, where $\log\mathbb{O}=-(g/\pi)(\pi^2+\sigma^2)=-2g\cA_4$ for any
kinematics, finite part included. These authors anticipated that this exponent is the area of a string
ending on four BMN geodesics and rotating on the sphere, and noted that a direct sigma-model
computation is nontrivial~\cite{Bargheer:2019exp}. The above consideration supplies this construction
explicitly. Attentive readers may notice that the finite parts in Eqs.~\eqref{eq:FFexact} and \eqref{eq:A4},
$-2\pi g$ and $-\pi g$, are twice the strong-coupling limits of the null-limit constants in
Eq.~\eqref{eq:BBPS} and of the null octagon. This reflects the order of limits, as established for
the octagon in Ref.~\cite{Belitsky:2020qrm}.

Equations~\eqref{eq:FFexact} and \eqref{eq:A4} imply, at $\chi=Q/(2M)=\sqrt{ST}/(2M^2)$,
\begin{equation}
\cA_{\rm FF}(\chi)=2\,\cA_4(\chi)\,,\qquad\text{i.e.}\qquad \cF^{\rm off}_2=(\cM^{\rm off}_4)^2\,,
\label{eq:doubling}
\end{equation}
extending the null-limit relation $\log\cF^{\rm off}_2=2\log\mathbb O$~\cite{Belitsky:2022itf,Belitsky:2023ssv}
to the classical areas for any kinematics: at equal $\chi$, the vortex charge of the form factor is
twice that of the amplitude. This compares the two at equal octagon argument, $Q^2/M^2=ST/M^4$; at
equal energy, $S=T=Q^2$, one finds instead $\log\cM^{\rm off}_4\simeq2\log\cF^{\rm off}_2$ at
double-logarithmic accuracy.

\section*{One loop: a sum over dispersion relations}

Beyond the classical level, $-\log\cF^{\rm off}_2=2g\cA+I_1+O(g^{-1})$. On shell, the cusp is
homogeneous, and the one-loop correction is a constant density times the
area~\cite{Frolov:2002av,Alday:2007mf},
\begin{multline}
I_1^{\rm on}=\cA_{\rm on}\!\int_0^\infty\!\frac{dk}{2\pi}\Big[\sqrt{k^2+4}+2\sqrt{k^2+2}\\
+5k-8\sqrt{k^2+1}\Big]=-\frac{3\log2}{2\pi}\cA_{\rm on},
\label{eq:AM}
\end{multline}
with $\cA_{\rm on}=\frac14\log^2(Q^2/m^2)$ set by the internal mass, giving $\Gc=2g-3\log2/(2\pi)$.
Off shell, the infrared scale is $M$, which enters only through $\nu$, and the background is
inhomogeneous. The classical fields depend on position only through $x=\rho/\nu$, so at large $\nu$
the background is locally homogeneous on the scale of the fluctuations, and $I_1$ is the integral
of a local vacuum energy. At each point, the background is labeled by $t=\sinh^2\alpha=(1-x)/x$,
which interpolates between the cusp ($t\to\infty$ at the center) and the BPS strip ($t\to0$ at
the rim). The eight transverse bosons and eight Green-Schwarz fermions, coupled by a normal-bundle
connection of unit strength, have the dispersion relations
\begin{align}
\omega_{S}^2&=p^2+1\quad(\times4)\,,\qquad
\omega_{A}^2=p^2+2t+1\quad(\times2)\,,\nonumber\\
\omega_\pm^2&=p^2+2(t+1)\pm2\sqrt{(t+1)^2+p^2}\,,\nonumber\\
\omega_{F,\pm}&=\sqrt{p^2+t+1}\pm\tfrac12\quad(\times4\ \text{each})\,,
\label{eq:dispersion}
\end{align}
where $S$ labels sphere directions transverse to the great circle, $A$ AdS directions transverse
to $AdS_3$, and $\pm$ the AdS normal mixed with a sphere direction by the connection. The
zero-point energy and its integral over the disk,
\begin{equation}
\varepsilon_1=\!\int_0^\infty\!\!\frac{dp}{2\pi}\Big[\sum_B\omega_B-\sum_F\omega_F\Big],\
I_1=\nu^2\!\int_0^\infty\!\!\frac{2\pi\varepsilon_1\,dt}{(1+t)^3},
\label{eq:eps1}
\end{equation}
are elementary and give
\begin{equation}
I_1=-\nu^2\log2=-\frac{\log2}{\pi^2}L^2\,,\qquad \Go=\frac{4g}{\pi}-\frac{2\log2}{\pi^2}+\dots\,,
\label{eq:I1final}
\end{equation}
in agreement with Eq.~\eqref{eq:Goct}. For four legs the angular range doubles, so that
$I_{1,4}=-2\nu^2\log2$, which can be tested against the strong-coupling expansion of the octagon
at fixed kinematics~\cite{Belitsky:2020qrm}. On our line it reads
\begin{equation}
\log\mathbb O=-\frac{g}{\pi}\big( \sigma^2+\pi^2\big)+\frac12\log g+B(\sigma)+O(1/g)\,,
\label{eq:BKstrong}
\end{equation}
with numerically $B=0.035\,\sigma^2+0.313\,\mathcal L+1.208$, $\mathcal L=\log\sigma+\gamma_E-\log2\pi$.
On the exact map $\sigma=2\pi\nu$, $-I_{1,4}=(\log2/2\pi^2)\,\sigma^2\simeq0.0351\,\sigma^2$
reproduces the $\sigma^2$ term of $B$. The leading coefficient is robust: at finite $\nu$, the exact
operators obey a sum rule whose ultraviolet coefficient is the curvature density
$-\Delta\log\sinh\alpha$~\cite{Drukker:2000ep}, a total derivative that cannot affect the $L^2$
term. Nor does the infinite exterior of the disk contribute. For $\rho>\nu$, $\alpha$ is
exponentially small but its gradient is not, and the fluctuations pair into mass-one modes with
opposite shifts, $\sqrt{p^2+1}\pm\nu/\rho$ for the bosonic pair and $\pm\nu/(2\rho)$ for the fermions,
whose zero-point energies cancel identically.

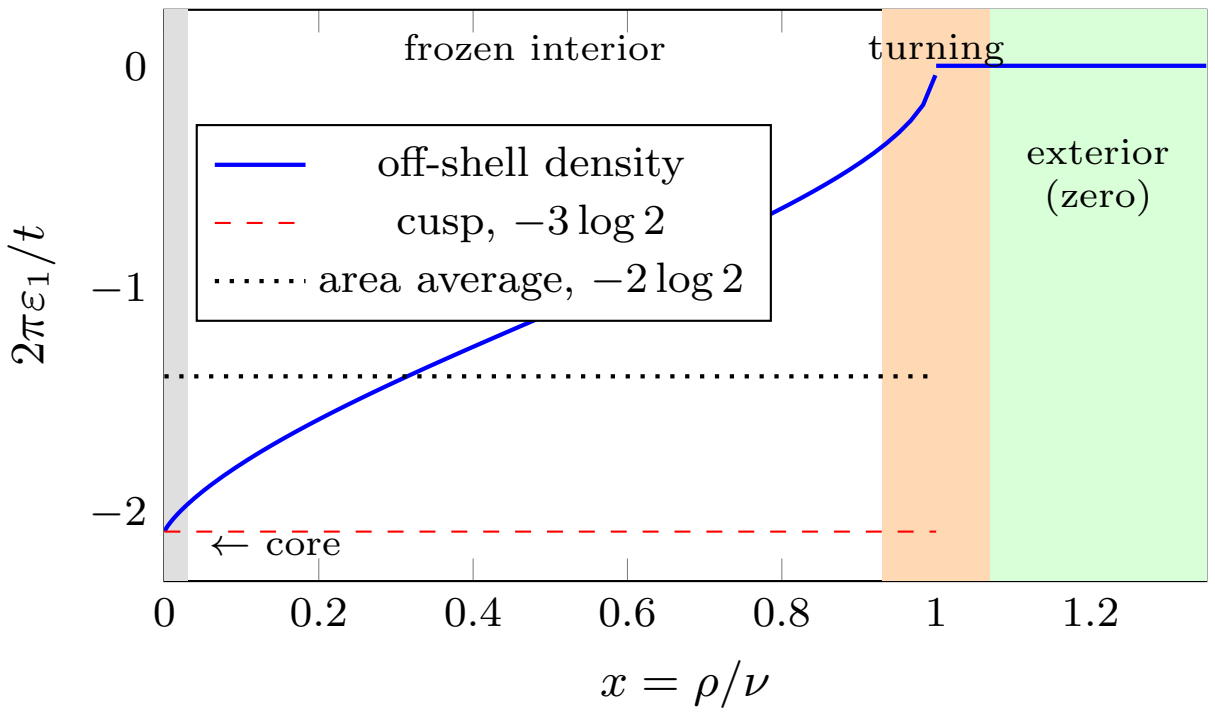
\begin{figure}[t]
\begin{tikzpicture}
\begin{axis}[width=0.98\columnwidth,height=0.62\columnwidth,
 xlabel={$x=\rho/\nu$}, ylabel={$2\pi\varepsilon_1/t$},
 xmin=0,xmax=1.35,ymin=-2.3,ymax=0.25,
 legend style={at={(0.03,0.80)},anchor=north west,font=\footnotesize},
 xtick={0,0.2,0.4,0.6,0.8,1,1.2},
 tick label style={font=\footnotesize},label style={font=\small}]
\fill[gray!25] (axis cs:0,-2.3) rectangle (axis cs:0.03,0.25);
\fill[orange!30] (axis cs:0.93,-2.3) rectangle (axis cs:1.07,0.25);
\fill[green!15] (axis cs:1.07,-2.3) rectangle (axis cs:1.35,0.25);
\addplot[thick,blue] coordinates {(0.00010,-2.07847) (0.00013,-2.07822) (0.00017,-2.07791) (0.00022,-2.07751) (0.00028,-2.07701) (0.00036,-2.07638) (0.00047,-2.07560) (0.00061,-2.07462) (0.00079,-2.07341) (0.00103,-2.07189) (0.00133,-2.07000) (0.00173,-2.06765) (0.00224,-2.06473) (0.00290,-2.06113) (0.00375,-2.05667) (0.00486,-2.05117) (0.00630,-2.04441) (0.00816,-2.03611) (0.01057,-2.02594) (0.01370,-2.01352) (0.01775,-1.99838) (0.02299,-1.97999) (0.02979,-1.95772) (0.03859,-1.93080) (0.05000,-1.89838) (0.06000,-1.87170) (0.07592,-1.83181) (0.09183,-1.79442) (0.10775,-1.75899) (0.12366,-1.72516) (0.13958,-1.69266) (0.15549,-1.66131) (0.17141,-1.63093) (0.18732,-1.60141) (0.20324,-1.57263) (0.21915,-1.54452) (0.23507,-1.51699) (0.25098,-1.48999) (0.26690,-1.46346) (0.28281,-1.43734) (0.29873,-1.41161) (0.31464,-1.38620) (0.33056,-1.36110) (0.34647,-1.33627) (0.36239,-1.31168) (0.37831,-1.28729) (0.39422,-1.26309) (0.41014,-1.23905) (0.42605,-1.21515) (0.44197,-1.19136) (0.45788,-1.16766) (0.47380,-1.14404) (0.48971,-1.12046) (0.50563,-1.09691) (0.52154,-1.07338) (0.53746,-1.04982) (0.55337,-1.02624) (0.56929,-1.00260) (0.58520,-0.97889) (0.60112,-0.95507) (0.61703,-0.93113) (0.63295,-0.90704) (0.64886,-0.88277) (0.66478,-0.85829) (0.68069,-0.83357) (0.69661,-0.80857) (0.71253,-0.78326) (0.72844,-0.75758) (0.74436,-0.73150) (0.76027,-0.70495) (0.77619,-0.67786) (0.79210,-0.65016) (0.80802,-0.62176) (0.82393,-0.59255) (0.83985,-0.56239) (0.85576,-0.53110) (0.87168,-0.49848) (0.88759,-0.46423) (0.90351,-0.42796) (0.91942,-0.38909) (0.93534,-0.34676) (0.95125,-0.29949) (0.96717,-0.24447) (0.98308,-0.17450) (0.99900,-0.04218) };
\addlegendentry{off-shell density}
\addplot[thick,blue,forget plot] coordinates {(1,0) (1.35,0)};
\node[font=\scriptsize,anchor=north] at (axis cs:0.48,0.22) {frozen interior};
\node[font=\scriptsize,anchor=west] at (axis cs:0.035,-2.15) {$\leftarrow$ core};
\node[font=\scriptsize,anchor=north] at (axis cs:1.0,0.22) {turning};
\node[font=\scriptsize,anchor=north,align=center] at (axis cs:1.21,-0.25) {exterior\\(zero)};
\addplot[dashed,red,domain=0:1] {-3*ln(2)};
\addlegendentry{cusp, $-3\log2$}
\addplot[dotted,thick,black,domain=0:1] {-2*ln(2)};
\addlegendentry{area average, $-2\log2$}
\end{axis}
\end{tikzpicture}
\caption{One-loop vacuum energy per unit proper area across the off-shell worldsheet, in
units of $1/(2\pi)$. It interpolates between the on-shell cusp value at the center and zero at
the BPS edge; its area average is $2/3$ of the cusp value. Shaded bands: regions outside the
frozen treatment, subleading in $\nu$.}
\label{fig:density}
\end{figure}

The spectrum~\eqref{eq:dispersion} has a direct flux-tube meaning. In proper units, $k=p/\sqrt t$,
it is the cusp spectrum deformed by $\ell^2=1/t$, exactly as for the long string spinning in
AdS$_5$ with angular momentum on S$^5$~\cite{Frolov:2006qe}. The five massless sphere modes of the
cusp form the $O(6)$ sigma model whose particles are the GKP scalar holes~\cite{Alday:2007mf}, and
$\ell$ measures the local density of holes. As in an O(6) model at finite charge density, the
holes condense into the rotation $\psi=iu$ and gap the sphere modes: four acquire the mass $\ell$,
the fifth becomes a Goldstone mode mixed with the AdS normal, and the fermions split by $\pm\ell/2$,
as for a chemical potential. The off-shell worldsheet is thus a GKP string with a
position-dependent hole density, empty at the center and dense at the BPS rim, where bosons and
fermions cancel. Accordingly, the one-loop density interpolates between the cusp value and zero
(Fig.~\ref{fig:density}). Since the proper area element is $t$ times the coordinate one, the vacuum
energy per unit proper area is $E_1(\ell)\equiv\varepsilon_1(t)/t$ at $t=1/\ell^2$. This is the one-loop
energy density of the long spinning string with angular momentum density
$\ell$~\cite{Frolov:2006qe}, and it reduces to the cusp value $E_1(0)=-3\log2/(2\pi)$. In these terms
Eq.~\eqref{eq:eps1} reads
\begin{equation}
I_1=2\pi\nu^2\int_0^1dx\,(1-x)\,E_1\big(\ell(x)\big)\,,\qquad \ell^2=\frac{x}{1-x}\,,
\label{eq:I1ell}
\end{equation}
where $2\pi\nu^2(1-x)\,dx$ is the proper area element. Setting $\ell=0$ everywhere returns
Eq.~\eqref{eq:AM}: the cusp density applied to the whole off-shell area would overshoot the
answer by a factor of $3/2$. The actual average is $2/3$ of the cusp value, which turns
$-3\log2/(2\pi)$ into the $-\log2/\pi$ of $\Go$. In this language, the octagon anomalous dimension 
is a weighted average of generalized scaling functions, i.e., of GKP energies at fixed hole density: 
the semiclassical form of the hole-gas mechanism of Ref.~\cite{Belitsky:HoleGas}, valid where the 
hole density exceeds the O(6) mass gap. Full details of these considerations will be presented elsewhere.

\section*{Conclusions}

We have found the string duals of the off-shell Sudakov form factor and the four-leg
Coulomb-branch amplitude. Their areas, known in closed form, explain the $1/\pi$ in $\Go$
geometrically, reproduce the strong-coupling octagon and the relation $\cF^{\rm off}_2=(\cM^{\rm off}_4)^2$, 
and their one-loop correction correctly reproduces the second term of $\Go$. The worldsheet is a GKP flux tube 
whose hole density interpolates between the on-shell cusp and a BPS state, the semiclassical counterpart of the 
hole gas of Ref.~\cite{Belitsky:HoleGas}. There are several open questions that our study unveils: these include the 
complete one-loop determinant, which should reproduce $\frac12\log g+B(\sigma)$; the walking regime~\cite{Walking}, 
which requires a finite-strip solution; multi-leg amplitudes, suggested by the conical family with $2/(1-p)\in\mathbb Z$; 
and the identification of the two coupled hole gases on the worldsheet. 

\begin{acknowledgments}
We acknowledge assistance from ChatGPT and Claude in the preparation of the manuscript.
\end{acknowledgments}

\end{document}